# Determination of the Phase Boundary between Hexagonal and Cubic Diamond

*Menghan Wang, Yangbin Wang, Yihan Dou, ZeYu Wang, Jingye Li, Jingyi Liu, Duanwei He, and Li Lei**

*Institute of Atomic and Molecular Physics, Sichuan University, Chengdu 610065, Sichuan, China*

**Corresponding Author. E-mail: Li Lei (lei@scu.edu.cn)*

**Abstract**

Hexagonal diamond (HD) has attracted considerable attention owing to recent advances in phase-pure bulk synthesis. However, the pressure-temperature ($P$-$T$) conditions for HD remain poorly constrained, and the phase boundary between HD and cubic diamond (CD) remains ambiguous. In this work, we determined the phase boundary between HD and CD by quantitatively analyzing the relative mass fractions of CD and HD in quenched samples recovered from laser-heated diamond anvil cell (LHDAC) experiments conducted at 25–50 GPa along the 2300 K (±100 K) isotherm. Our results show that the relative HD mass fraction in the recovered products increases monotonically with pressure, from 18.9% at 25 GPa to 68.4% at 50 GPa, allowing the boundary between CD and HD to be drawn in the $P$-$T$ phase space.

**Keywords:** Hexagonal diamond; Cubic diamond; Phase boundary; Synchrotron X-ray diffraction; Laser-heated diamond anvil cell (LHDAC)

## 1. Introduction

Hexagonal diamond (HD), also known as lonsdaleite, was first identified in 1967 in fragments of the Canyon Diablo meteorite in the United States[1]. Owing to its theoretically predicted superior indentation strength [2] and favourable electronic transport and doping properties [3], HD has attracted considerable interest in the fields of superhard materials and wide-bandgap semiconductors. HD and cubic diamond (CD) are $sp^3$-bonded carbon polymorphs distinguished by the stacking sequence of their close-packed carbon layers: AB along [0001] in HD and ABC along [111] in CD.[4] The metastability of HD complicates its synthesis, while its structural resemblance to stacking-disordered CD renders unambiguous phase identification challenging and this similarity has prompted the argument that HD is not a discrete material but rather faulted and twinned CD [5], a long-standing controversy that continues to be scrutinized [6]. Recently, phase-pure bulk HD has been successfully synthesized, demonstrating its structural stability and superior hardness. For example, Chen *et al.* [7] obtained nearly phase-pure HD by laser heating single-crystal graphite at 50 GPa and 1800 K, and synthesised bulk HD from highly oriented pyrolytic graphite (HOPG) at 30 GPa and 1400 °C. Additionally, Yang *et al.* [8] reported bulk HD from single-crystal graphite at 20 GPa and 1400 °C, while Lai *et al.* [9] obtained millimetre-sized, phase-pure HD by compressing HOPG along its *c*-axis at 20 GPa and 1300 °C.

The synthesis of HD from graphite has been extensively investigated using shock compression and static high-pressure, high-temperature methods. In 1967, Bundy and Kasper first synthesized HD from graphite at 13 GPa and above 1000 °C, noting that lower temperatures favored the formation of metastable HD over CD within the conditions investigated [10]. Subsequently, Wheeler *et al.* [11] employed shock compression to synthesize diamond and discussed the competition between cubic and hexagonal stacking during the graphite-to-diamond transformation. Ensuing static high-pressure studies identified temperature as a primary parameter governing phase selection. For example, Yoshiasa *et al.* [12] reported that at 20 GPa, the HD:CD mass ratio was approximately 50:50 in products obtained at 800–1400 °C, but decreased to approximately 20:80 at 1600 °C. This kinetic preference for HD at lower temperatures was further supported by Irifune *et al.* [13]. Consistently, large-volume press (LVP) high-pressure experiments on highly oriented pyrolytic graphite (HOPG) at 15 GPa by Isobe *et al.* [14] and Luo *et al.* [15] demonstrated that increasing the synthesis temperature enhanced the CD diffraction features at the expense of those assigned to HD. Collectively, these observations indicate that while higher temperatures promote the overall graphite-to-diamond transformation, they simultaneously shift the product assemblage toward CD under the investigated conditions.

Pressure plays a key role in governing the transformation from graphite to different types of diamond. For instance, Chen *et al*. [7] demonstrated that heating single-crystal graphite at 1800 K from 20 to 50 GPa shifts the assemblage from CD-dominated to nearly pure HD. Similarly, Yuan *et al*. [16] obtained a composite of CD and HD at 15 GPa and nearly phase-pure HD at 20 GPa using HOPG at 1773 K. Beyond the magnitude of pressure, phase selection is highly sensitive to the precursor structure and local stress state. Shock-compression experiments by Erskine *et al*.[17] indicated that loading AB-stacked graphite along the *c*-axis favors HD formation. This is corroborated by recent static studies where bulk HD was obtained from both single-crystal graphite [8] and HOPG [9] compressed along the *c*-axis, highlighting the crucial role of loading geometry. Furthermore, Ma *et al*. [18] showed that curved graphite locally promotes HD nucleation within a CD matrix at 15 GPa and 2300 K. From a theoretical and experimental perspective, simulations by Xu *et al*. [19] indicated that interlayer stress regulates the intermediate structures and subsequent HD pathway by modifying graphite layer slip, and combined theoretical–experimental studies have further identified key factors governing HD formation [20]. Collectively, these studies indicate that at a fixed temperature, increasing pressure—alongside optimized precursor structure and loading direction—can drive the conversion toward HD-dominated products. However, quantitative constraints on the phase boundary between HD and CD in the pressure–temperature (*P*-*T*) phase space remain limited.

Therefore we investigated the transformation from nanoflake hexagonal graphite to diamond (CD and/or HD) at 25–50 GPa and 2300 K(± 100 K) by laser-heated diamond anvil cell (LHDAC). By means of Rietveld refinement of the synchrotron XRD patterns of the recovered products, we constrain the phase boundary between CD and HD in *P*-*T* phase space.

## 2. Experimental

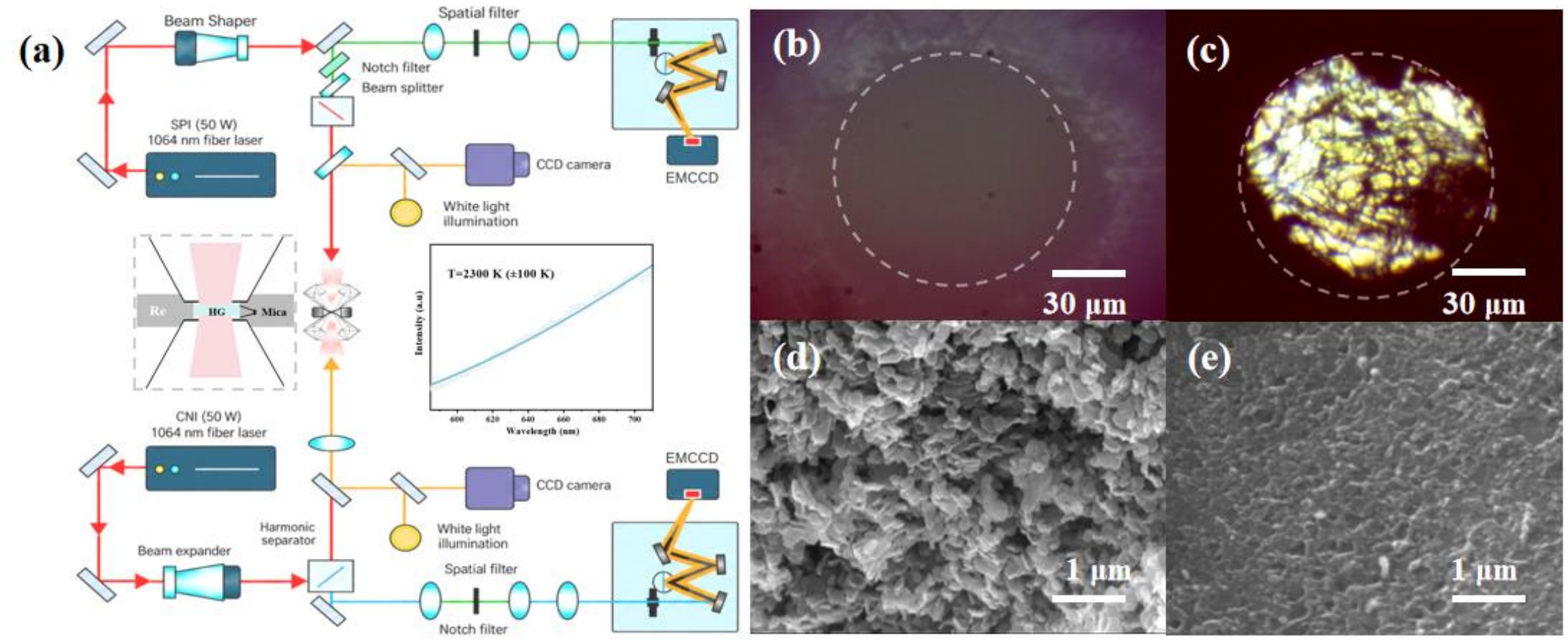

**Fig. 1.** (a) Double-sided LHDAC optical path used in this work (HG: hexagonal graphite), inset is the typical Planck’s blackbody radiation formula thermometry fftting curve. Micrograph image of the sample chamber (white dashed line shows the sample chamber) at 50 GPa (b) before and (c) after laser heating. (d) The typical SEM image of the starting material nanoflake graphite. (e) The typical SEM image of the recovered product after laser heating , quenching and decompression to ambient condition.

The LHDAC experiments were conducted at the Extreme-condition Spectroscopy Lab. (ESL) at Sichuan University, and the main optical paths of the laser heating experiments are shown in Fig. 1(a). In the laser heating experiments, a 1064 nm CW fiber laser (SPI) with a maximum output power of 50 W was used for the upper side, and a 1064 nm CW fiber laser (CNI) with a maximum output power of 50 W was used for the lower side. The laser heating objective was a Mitutoyo M Plan Apo NIR 5× (W.D. = 37.5 mm, N.A. = 0.14). Furthermore, a Flat Top Beam Shaper (π Shaper 6–6, Adloptica) was used for beam shaping to reduce the temperature gradient. A Planck black-body radiation method [24] was employed to measure the temperature of the DAC sample chamber using an Andor SR-303i-B spectrometer and a Mitutoyo M Plan Apo NIR 5× objective.

High-pressure Raman and *in-situ* X-ray diffraction experiments were performed using a symmetric diamond anvil cell (DAC) with an anvil diameter of 300 μm. A 250 μm-thick rhenium (Re) gasket was pre-compressed to about 30 μm, and a circular sample chamber with a diameter of about 100 μm was cut in the middle of the pre-compressed sealing cushion using a 1064 nm laser.

The precursor used in this work was nanoflake hexagonal graphite, synthesized via a High-pressure Solid-state Metathesis (HSM) reaction between $Li_2CO_3$ and hexagonal boron nitride (hBN) in a 1:1 molar ratio. This HSM route, first reported by Lei *et al*. [21], utilized a LVP at 5 GPa and 1500 °C for 3 min. Using this precursor, Li *et al*. [22] previously synthesized nano-polycrystalline diamond (NPD) by LHDAC technology. The nanoflake graphite consists of flake-like particles with lateral dimensions of approximately 300–500 nm and thicknesses of approximately 20–30 nm [Fig. 1(d)].

Graphite synthesized by HSM was loaded into the sample chamber, and mica sheets with a thickness of 2 μm were placed on the top and bottom surfaces of the sample as thermal insulation layers [Fig. 1(b)]. The pressure of the sample chamber was calibrated using the stress-induced diamond Raman peak following the calibration pressure method [23]. The samples were compressed to 25, 32, 36, 42, and 50 GPa and then heated at about 2300 K for 15 min, followed by quenching under high pressure and slow decompression for recovery [Fig. 1(c)].

In our Raman spectroscopy experiments, the excitation source was a 532 nm solid-state laser (RGB Nova Pro, 300 mW), with an output power of 50 mW and a spot size of approximately 5 μm during measurement. The scattered light was collected through a Mitutoyo M Plan Apo SL 20× objective (W.D.=34 mm, N.A.=0.28). The spectrometer (Andor SR-303i-B) was equipped with an 1800 g/mm holographic grating providing a resolution of 0.5 $cm^{-1}$ and an EMCCD (Andor DU970P-UVB). The exposure time was 3 s, and the accumulation number was 20. Raman characterization of the recovered products was performed after decompression and removal from the DAC to avoid interference from the diamond anvil signal.

X-ray diffraction (XRD, DX-2700, Dandong Haoyuan, China) with Cu-K$\alpha$ radiation ($\lambda$ = 1.54056 Å) was used to characterize the graphite precursor at room temperature. Synchrotron XRD experiments were performed at the ID31 high-pressure beamline of the High Energy Photon Source (HEPS) using monochromatic X-rays with an energy of 30 keV and a wavelength of 0.4133 Å, and a focused beam size of approximately 5 μm × 5 μm. Spectral conversion and noise removal of the diffraction ring images were performed using Dioptas. Rietveld refinement of the diffraction patterns was performed using GSAS-II with a two-phase model comprising CD (*Fd-3m*) and HD ($P6_3/mmc$), from which the relative mass fractions of the two phases were obtained. The micromorphology of the precursor [Fig. 1(d)] and recovered products [Fig. 1(e)] was observed by scanning electron microscopy (SEM, JSM-IT500HR, JEOL) at an accelerating voltage of 20 kV.

## 3. Results and discussion

### *3.1 Raman spectroscopy and X-ray diffraction analysis of the compressed graphite*

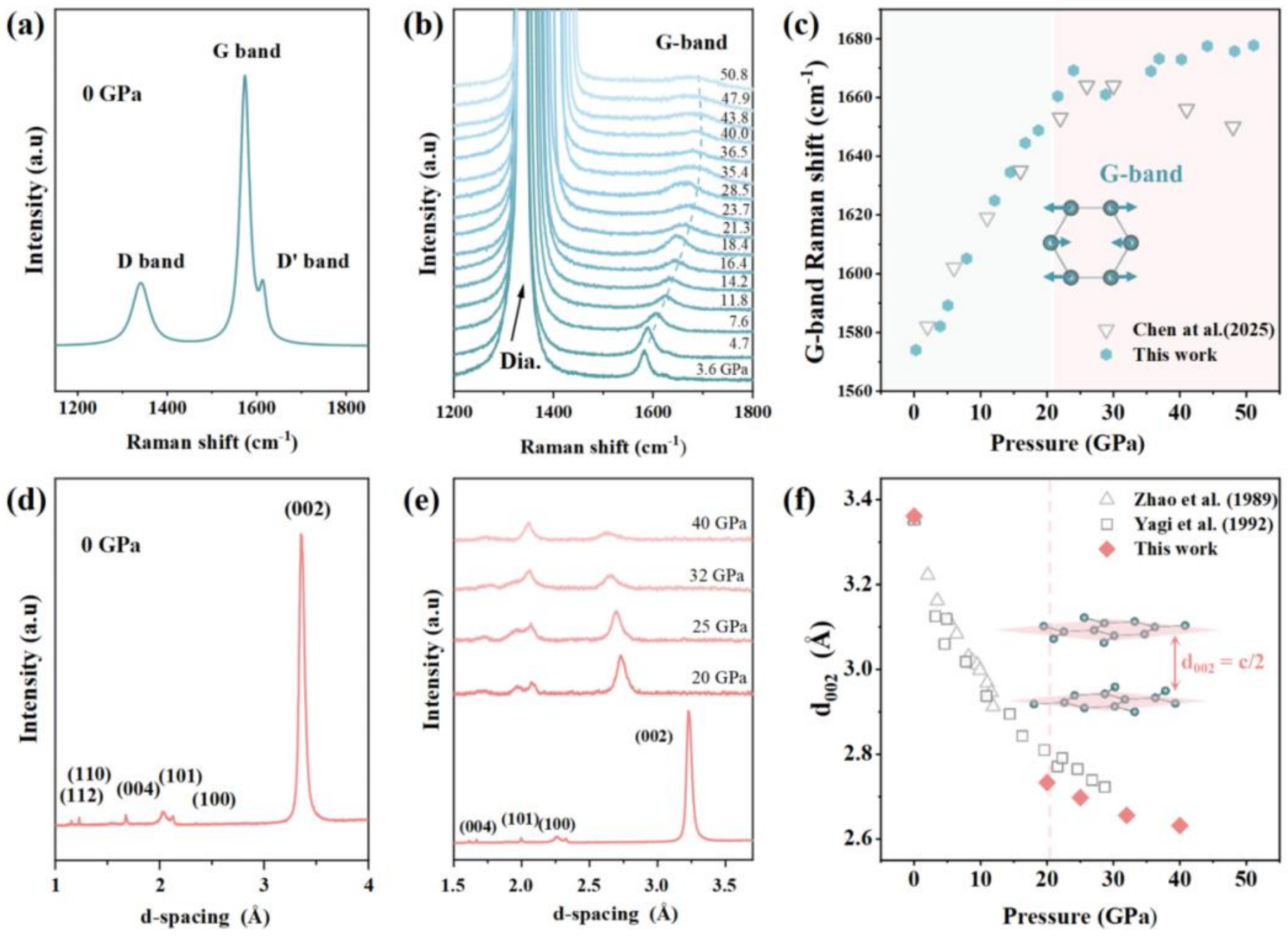

**Fig. 2.** (a) Atmospheric-pressure Raman spectrum of nanoflake hexagonal graphite precursor. (b) High-pressure Raman spectra of graphite ( “Dia.” denotes the Raman signal from the diamond anvil cell) . (c) Pressure-dependent G-band vibrational frequency of the graphite and comparison with Ref. [7]. (d) Atmospheric-pressure XRD pattern of the graphite precursor. (e) High-pressure XRD patterns of graphite. (f) Pressure-dependent graphite (002) interplanar spacing and comparison with the Ref. [27-28].

The Raman spectra and XRD patterns obtained during room-temperature compression are presented in Fig. 2. At atmospheric pressure, the graphite precursor exhibits a characteristic G band [Fig. 2(a)], which corresponds to the $E_{2g}$ symmetric phonon mode and reflects the in-plane stretching vibration of the $sp^2$ covalent C–C bonds [25]. The peak position and linewidth of this G band serve as direct indicators of the structural integrity and degree of graphitic order. Upon initial compression [Fig. 2(b)], the G band exhibits a continuous blue shift, as summarized in the pressure–frequency plot in Fig. 2(c). This frequency increase reflects the progressive in-plane lattice contraction and the resulting stiffening of the C–C bonds. Notably, above approximately 25 GPa, the G-band frequency deviates from the established linear trend, accompanied by significant peak broadening and an anomalous downshift. This behavior is generally attributed to pressure-induced out-of-plane buckling and interlayer slip, which perturb the originally flat in-plane $sp^2$ structure and introduce local stress. This observation is consistent with the results reported by Chen *et al.* [7] shown in Fig. 2(c). In addition to the Raman response, the XRD results further elucidate the structural evolution of graphite. Fig. 2(d) displays the XRD pattern of the precursor at atmospheric pressure, which exhibits the typical diffraction features of hexagonal graphite, dominated by the (002) reflection corresponding to the interplanar spacing of the graphitic layers. As shown in Fig. 2(e), all diffraction peaks shift to lower $d$-spacings with increasing pressure, indicating a continuous reduction of the interplanar distances. Notably, $d_{002}$ exhibits the most pronounced change, decreasing from about 3.36 Å at atmospheric pressure to 2.63 Å at 40 GPa. Meanwhile, the (002) peak broadens and weakens in intensity, indicating basal-plane slip and increased stacking disorder. Fig. 2(f) plots the pressure dependence of $d_{002}$, with the red dashed line indicating $d_{002} = c/2$ (the ideal AB stacking distance). This continuous reduction in $d_{002}$ is consistent with the pressure-induced buckling and structural evolution toward post-graphite phases [26], as observed in recent synchrotron XRD studies of single-crystal graphite. The interlayer compression shows an initial rapid contraction followed by a slower, more gradual decrease, and this overall trend agrees well with previous reports by Zhao *et al.* [27] and Yagi *et al.* [28].

These results indicate that the graphite precursor undergoes pressure-dependent changes in interlayer spacing and in-plane strain prior to laser heating. To assess the influence of synthesis pressure on phase selection during graphite-to-diamond conversion, we quantified the relative mass fractions of CD and HD in products recovered from experiments conducted at 25–50 GPa and 2300 K (±100 K).

## *3.2 Quantitatively analysis of the relative mass fractions of CD and HD*

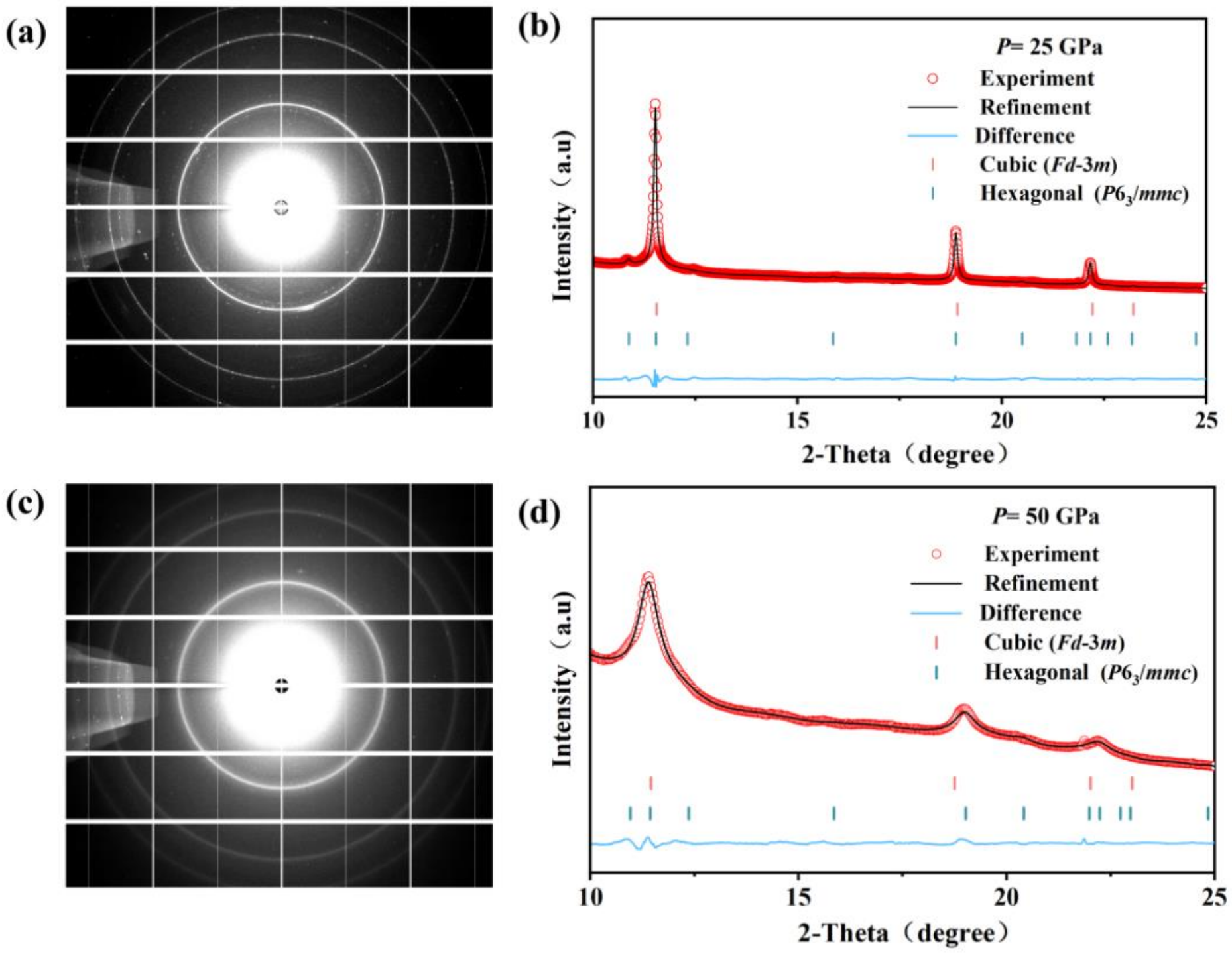

**Fig. 3.** Comparison of synchrotron XRD patterns of recovered products synthesized at the lowest (25 GPa) and highest (50 GPa) pressures. 2D XRD image and corresponding Rietveld full-profile refinements of the products synthesized at (a, b) 25 GPa, 2300 K and (c, d) 50 GPa, 2300 K.

Fig. 3 presents the two-dimensional synchrotron XRD patterns and corresponding Rietveld refinements of products recovered from experiments at 25 GPa, 2300 K and 50 GPa, 2300 K. Both samples exhibit Debye–Scherrer rings [Fig. 3((a, c)], consistent with their polycrystalline character. The integrated diffraction patterns were refined in GSAS-II using a two-phase model comprising CD (*Fd-3m*) and HD ($P6_3/mmc$) [Fig.

3((c, d)]. The relative HD mass fraction increases from 18.9% at 25 GPa to 68.4% at 50 GPa, indicating a change from CD-dominated to HD-dominated products. The profile $R$ factors are $R_{\mathrm{wp}}$ = 1.98% and $R_{\mathrm{p}}$ = 1.47% for the sample synthesized at 25 GPa and 2300 K, and $R_{\mathrm{wp}}$ = 0.82% and $R_{\mathrm{p}}$ = 0.58% for the sample synthesized at 50 GPa and 2300 K.

**Table 1** Phase fractions and unit cell parameters of the products under different synthesis pressures.

| Pressure (GPa) | Relative content of HD (%) | HD ($P6_3/mmc$) | | CD ($Fd-3m$) |
| --- | --- | --- | --- | --- |
| | | $a$=$b$ (Å) | $c$ (Å) | $a$=$b$=$c$ (Å) |
| 25 | 18.9 | 2.525(4) | 4.114(7) | 3.568(5) |
| 32 | 21.7 | 2.525(6) | 4.119(3) | 3.577(8) |
| 36 | 23.1 | 2.523(4) | 4.119(6) | 3.577(4) |
| 42 | 29.1 | 2.521(5) | 4.118(8) | 3.577(5) |
| 50 | 68.4 | 2.516(5) | 4.155(3) | 3.593(7) |

The refined phase fractions and unit-cell parameters at all investigated pressures are summarized in Table 1. Fig. 4 compares the XRD patterns, Raman spectra, and the pressure dependence of the phase fractions of the recovered products. Fig. 4(a) shows that, with increasing synthesis pressure, the intensity of the XRD peaks assigned to HD gradually increases. Fig. 4(b) shows peak fits for the XRD patterns of the products synthesized at 25 and 50 GPa. CD reflections contribute more strongly to the fitted profile at 25 GPa, whereas HD reflections provide the dominant contribution at 50 GPa. The Raman spectra in Fig. 4(c) further support this trend. With increasing pressure, the sharp CD $T_{2g}$ band near 1332 $cm^{-1}$ becomes less distinct. This is consistent with contributions from the Raman-active modes of HD, $E_{2g}$, $A_{1g}$ and $E_{1g}$, with the $E_{1g}$ contribution potentially overlapping the CD band [29]. The HD bands exhibit broadening similar to that reported in Ref. [7]. These spectral changes agree with the increasing HD fraction determined by XRD refinement. As shown in Fig. 4(d), the relative mass fraction of HD increases monotonically from 18.9% at 25 GPa to 68.4% at 50 GPa. Notably, the increase in HD content is relatively gradual over 25–42 GPa, whereas it becomes much steeper over 42–50 GPa, consistent with the simulation results of Xu *et al*. [19]. Table 2 compares the unit-cell parameters of HD synthesized at 50 GPa and recovered to atmospheric pressure in this study with previously reported values [8,28,10]. The refined lattice parameters, $a$ = 2.516(5) Å and $c$ = 4.155(2) Å, agree well with those reported in the literature.

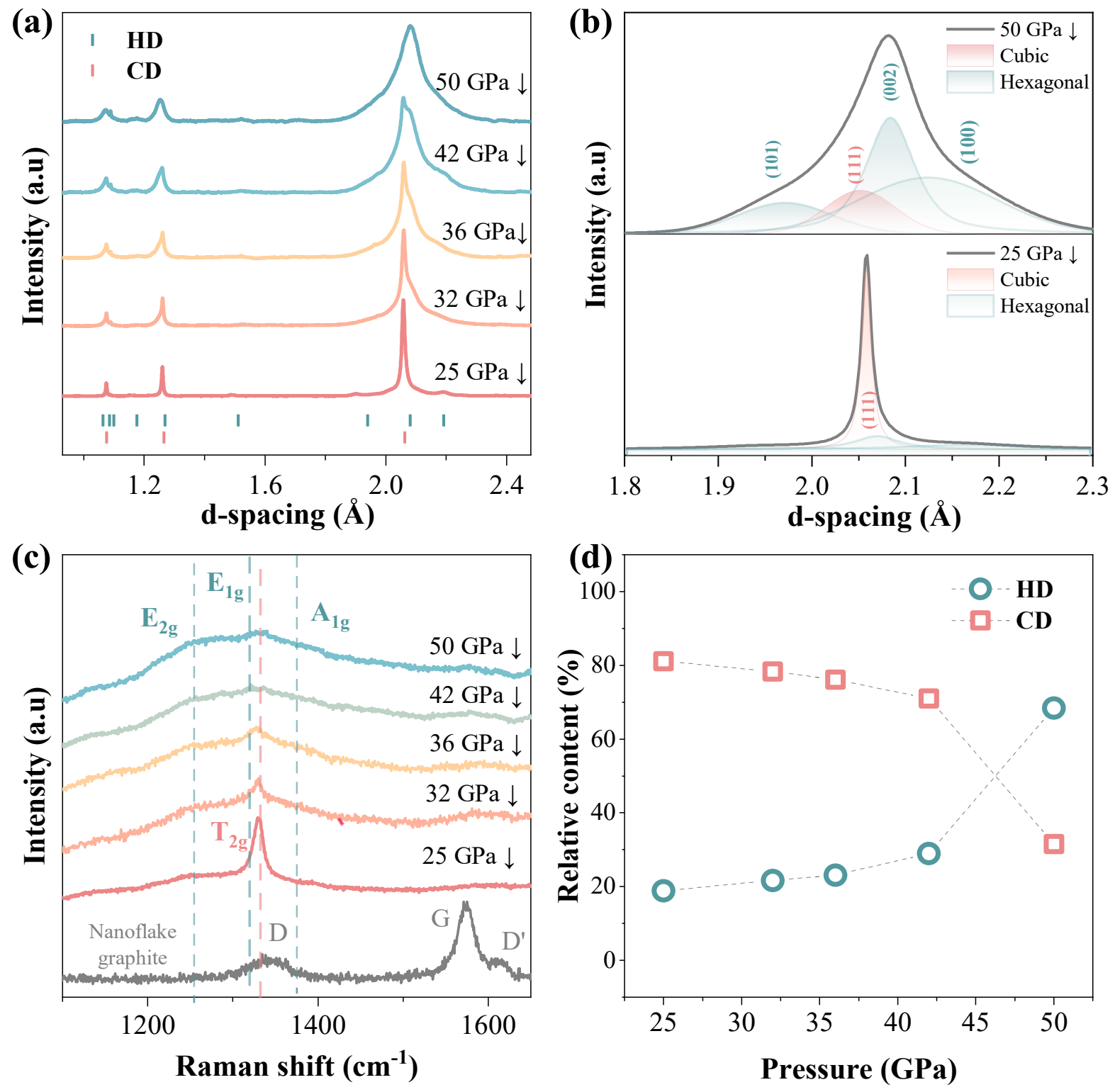

**Fig. 4.** Structural characterization and quantitative phase analysis of quenched products obtained at different synthetic pressures. (a) Synchrotron XRD patterns of the LHDAC recovered products, with the standard diffraction peak positions of CD and HD marked for reference. (b) Comparison of peak-fitting results for the XRD profiles of the products obtained at 25 and 50 GPa, 2300 K. (c) Raman spectra of the recovered products (blue and red dashed lines indicate the characteristic peak positions of HD and CD, respectively) and the graphite precursor. (d) Pressure dependence of the relative mass fractions of CD and HD determined by Rietveld refinement of the synchrotron XRD patterns.

**Table 2** Comparison of unit cell parameters of hexagonal diamond recovered to atmospheric pressure with previous studies [8,28,10].

| $P6_3/mmc$ | $a=b$ (Å) | $c$ (Å) |
| --- | --- | --- |
| This work | 2.516(5) | 4.155(3) |
| Yang (2025) | 2.52 | 4.16 |
| Yagi (1992) | 2.513(6) | 4.171(5) |
| Bundy (1967) | 2.52 | 4.12 |

### *3.3 Constraints on the formation boundary and pressure-dependent phase selection*

Fig. 5(a) compares the synthesis conditions and product phases obtained in this work with those reported previously [7–9,30–33]. Building on the synthesis data of Irifune *et al.* [13], we extend the experimental coverage of the *P-T* diagram to initial pressures of up to 50 GPa. The relative mass fractions obtained along the 2300 K isotherm provide quantitative constraints on the boundary between HD and CD.

The transformation from graphite to diamond involves basal-plane sliding, layer buckling, and interlayer bond formation [Fig. 5(b)]. Transient interlayer bonds precede diamond nucleation [34], and limited basal-plane sliding helps preserve the AB stacking that favors HD formation [20].

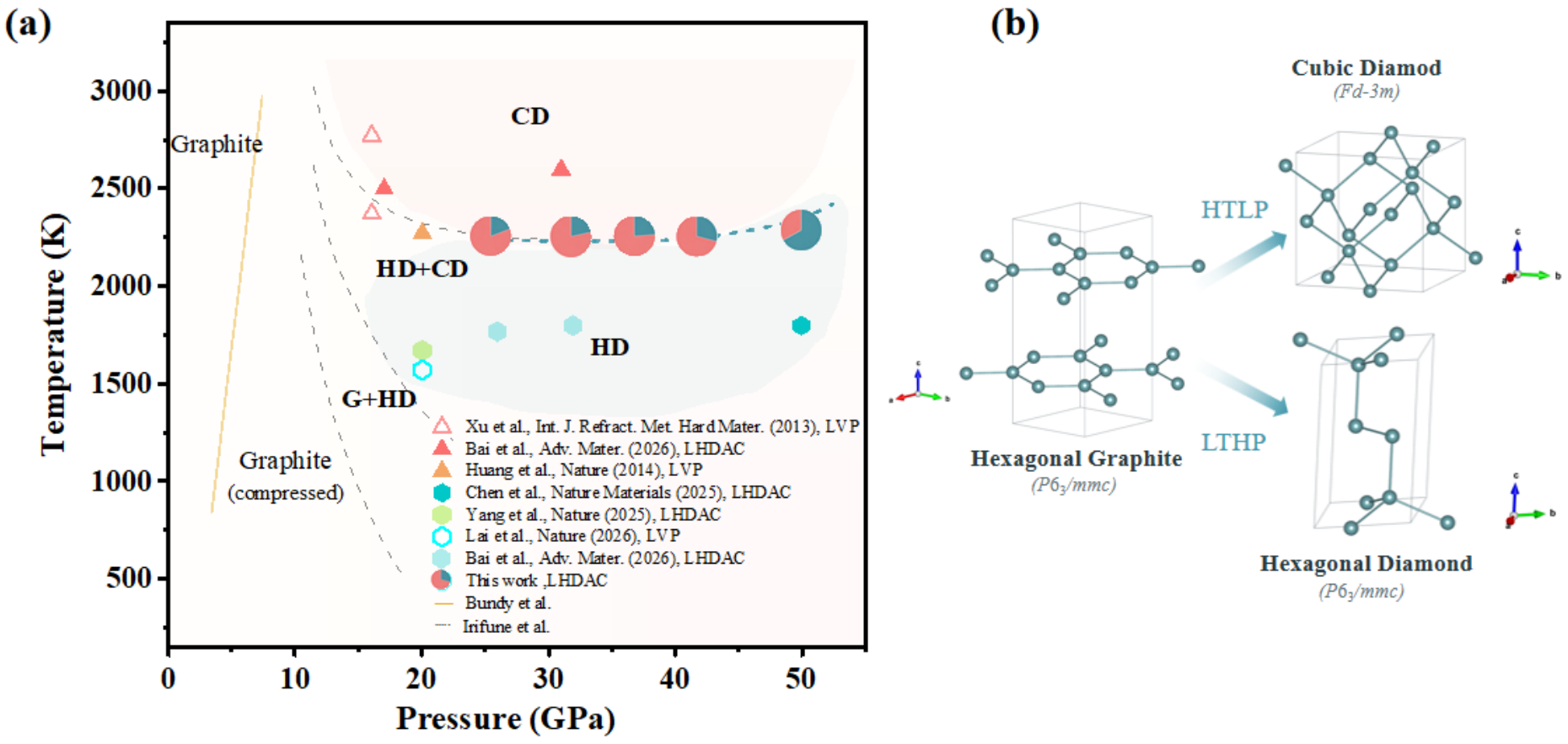

**Fig. 5.** (a) $P$-$T$ phase diagram of carbon, showing our synthesis conditions and product phases, compared with those previously reported in Refs. [7–9,13,30–33]. The blue dashed line marks the boundary between CD- and HD-dominated formation regimes. The pie charts indicate the relative mass fractions obtained from refinement (red: CD, blue: HD). (b) Schematic of the structural transformation pathways from hexagonal graphite to CD and HD.

The decrease in graphite interlayer spacing during room-temperature compression indicates that the precursor entered laser heating from different compression states. Higher initial pressures may help preserve AB stacking by suppressing thermally activated basal-plane sliding, thereby favoring HD formation [7,19,20]. The relative HD mass fraction increased with initial pressure, with a particularly pronounced rise between 42 and 50 GPa. This trend is consistent with the proposed influence of the initial compression state on phase selection.

## Conclusions

We quantified the relative mass fractions of CD and HD in products recovered from experiments at 25–50 GPa along the 2300 K (±100 K) isotherm. The relative HD mass fraction increased monotonically with pressure, from 18.9% at 25 GPa to 68.4% at 50 GPa, thereby quantitatively defining the boundary between HD-dominated and CD-dominated formation regimes along this isotherm in the $P$-$T$ phase space.

## CRediT authorship contribution statement

**Menghan Wang**: Writing – original draft, Visualization, Validation, Resources, Investigation, For mal analysis, Data curation. **Yangbin Wang**: Methodology. **Yihan Dou** : Validation. **ZeYu Wang**: Visualization. **Jingye Li:** Visualization. **Jingyi Liu**: Visualization. **Duanwei He**: Review. **Li Lei**: Writing – review & editing, Supervision, Project administration, Methodology, Funding acquisition, Conceptualization.

# Acknowledgement

We appreciate the support by the National Natural Science Foundation of China (Grant No. 12374013) and the Sichuan Engineering Research Center for High-Density Integration of Broadband Microwave Circuits under its funding guidelines program (Grant No. BMERC004-2024-09 and Grant No. BMERC004-2024-06) and Natural Science Foundation of Sichuan Province (Grant No. 2026NSFSC0028) .

# Data availability

The data that has been used is confidential.